# Who Thinks What About Whom? Recursive Mental Models of Other Agents in Human–Agent Interaction

Hirotaka Osawa
Keio University

## ABSTRACT

Mental model research in HCI has largely asked how people understand what a system is and how it works. We argue that this framing is insufficient once AI systems are designed, and perceived, as social agents, because such agents hold internal states concerning other humans and agents. Mental models of social agents are therefore *recursive*: a user may recognize that “agent A thinks that agent B thinks X, whereas B actually thinks Y.” We propose a level scheme separating the mechanism model (M0), the configuration model of how several agents are wired together (C), the model of the agent’s mind (M1), the model of the agent’s model of the user (M2), and models of what agents believe about one another (R), and distinguish this structure from simple anthropomorphism. Three configurations from the Dual Agent Model, a design framework for interaction with two social agents, illustrate phenomena that only recursive models can describe: a child noticing that a coach agent misjudges a peer agent, deliberation between opposing agents and the counterfeit relationship produced by covert collusion, and learning by teaching a protégé agent that a mentor agent evaluates. We derive elicitation methods targeting these levels and propose recursion depth as a shared descriptor for comparing studies.

## 1 Introduction

The mental model construct, borrowed from cognitive psychology [18], entered HCI to describe the internal representation people build of a system in order to explain and predict its behavior [4, 27]. Its use in human–AI interaction research has grown steadily, together with concerns about heterogeneous elicitation methods, conceptual overlap with folk theories and sensemaking, and the opacity of generative and agentic AI [33]. This position paper contributes a perspective from human–agent interaction (HAI), the field that studies AI systems designed and perceived as social others.

Our core claim is simple: *when the system is an agent, the mental model is recursive.* People respond to computers socially even when they know better [26, 31]. LLM-based agents strengthen this tendency: they address users in natural language, remember them across sessions, and adapt to what they infer about them. To predict such an agent, a user must model what it believes and wants, and what it believes about the user. A user who rephrases a request because “it probably thinks I’m a beginner” is reasoning with a second-order model. When several agents are present, the recursion extends to what the agents believe about one another. The device-model tradition in HCI, developed for systems that did not model their users, has limited room for this structure.

The claim is supported by two decades of HAI research on what happens when one user faces *two or more* agents. Conversations between two robots work as a “passive-social medium” that attracts and informs bystanders [15, 16]; observing two agents persuades more than being addressed by them [28]; groups of robots and of LLM agents induce conformity [32, 37, 40]; and two agents praising a learner improve skill consolidation more than one agent delivering the same praise [36]. None of these effects follows from what the individual agents are or can do. They arise from how the agents stand toward each other and toward the user, which is what a recursive mental model represents. As agentic AI turns multi-agent configurations (orchestrators and subagents, debating models, assistants that critique assistants) into everyday products, these phenomena become the general case. We contribute (1) a level scheme for recursive mental models, (2) an account of established multi-agent effects in its terms, with three examples from the Dual Agent Model (DAM) analyzed in depth, and (3) elicitation methods that target these levels.

## 2 From Device Models to Models of Minds

Classic accounts conceived mental models as models of devices: components, states, and mappings between user actions and system responses [21, 43]. When users take the *intentional stance* [9], they instead predict behavior by attributing beliefs and desires. People attribute agency and experience to non-human entities along systematic dimensions [11, 14]. For conversational and agentic AI this cannot be called a naive error: because the mechanism is opaque by design, it is often the most efficient predictive strategy available. Taking this stance does not mean believing that the agent thinks like a human, and the scheme below makes no claim that agents have minds: it describes what users represent in order to predict, whether or not those representations are accurate or endorsed on reflection. Describing an agent as a role-playing simulator and talking about what it “believes” can be held together [35].

Once the stance is taken, recursion follows. Developmental psychology distinguishes first-order theory of mind (“she thinks that X”) from second-order theory of mind (“she thinks that he thinks that X”) [29, 30]. Cooperative games with hidden information such as Hanabi require inferring what a partner knows and what the partner will infer from one’s own signals [2].

We distinguish the following levels, each of which can be accurate or inaccurate independently of the others.

**M0, mechanism model.** What the system is and how it produces behavior (e.g., a language model generating text from context; which files, tools, and filters determine its input).

**C, configuration model.** With several agents, how they are wired together: whether they share a base model, instructions, context, or an objective, and hence whether their outputs are causally independent. C is a mechanism-level belief about the multi-agent system (a multi-agent M0), not an attribution of mental states.

**M1, agent model.** What the agent perceives, knows, wants, and is likely to do. M1 is situation-specific: it attributes an epistemic or motivational state in order to predict behavior here and now.

**M2, meta-perceptive model.** What the agent believes about the user: their goals, competence, and how it regards them. (We borrow “meta-perception” from interpersonal perception research; M2 is a second-order user model, not the agent’s model of itself.)

**R, relational models.** With several agents, what one agent believes about another agent’s beliefs, which the user can recognize as diverging from what the other actually believes (“A thinks that B thinks X, but B actually thinks Y”). This is the multi-agent counterpart of second-order false-belief attribution [29]. R is reserved for such inter-agent belief attribution; beliefs about whether agents are independent sources belong to C.

The levels do not form a developmental staircase, and they belong to two stances. M0 and C are held in the design stance; M1, M2, and R in the intentional stance, where M2 is an M1 whose object is the user and R is an M1 whose object is another agent’s state (which may itself be about the user, so R can contain M2). The mechanism-level models constrain the intentional ones: an accurate M0 limits what an agent can “know,” and an accurate C decides whether an R attribution can be true. Whether the two stances coexist in a given user is a matter for empirical inquiry, not an assumption of the scheme. Social responses that persist despite contrary knowledge were documented for earlier computers [26]; for LLMs, a majority of surveyed users attributed some degree of conscious experience to a chatbot, and more so the more they used it [8]. Technically expert users may instead derive M1 from M0 (“the file is not in its context, so it does not know”), or reject M1 vocabulary altogether while still predicting behavior in its terms. We therefore expect M0 and M1 to conflict in some users and tasks, and we treat the consistency between a user’s mechanism-level and intentional models as something elicitation should measure. The boundary between M0 and M1 follows from this. A belief is M0 when it states a rule about the system’s inputs or processing that holds regardless of the situation; it is M1 when it attributes a situation-specific state used to predict behavior. If, for example, a user believes that a coding agent cannot read files listed in a .gitignore, that is thus an M0 misconception, no different from misunderstanding a .dockerignore. It becomes consequential through the M1 inference drawn from it (“so it has not seen my credentials”), and correcting the M0 rule corrects that inference.

*Adjacent constructs.* Anthropomorphism concerns *whether* people attribute human-like mind [11]; recursive mental models concern *how* attributed mind is used in prediction. A user can anthropomorphize without any M2 (seeing a robot as “happy”), and can reason at M2 while denying that the agent has a mind (“the system inferred from my history that I’m a novice”). Shared mental models [1] and mutual theory of mind [42] locate recursion between the user and one agent. The relational level R adds third-party recursion, in which the user need not figure at all. This is the level that multi-agent products make newly relevant, and the one for which existing elicitation methods offer the least.

## 3 Evidence from Human–Agent Interaction

If mental models of agents are recursive, the recursion should show wherever users face more than one agent. HAI research bears this out. Table 1 lists multi-agent effects established in HAI and adjacent fields, together with the inference that each presupposes. In every row, a first-order model that represents each agent separately leaves the effect unexplained. The rows of the table are of two kinds. Some require inter-agent belief attribution (R) or the agents’ regard for the user (M2); others require only the belief that the agents are independent sources (C). We separate them because they call for different probes and different disclosures.

**Table 1: Multi-agent effects established in HAI research and the inference each presupposes. C marks beliefs about source independence; M2 and R mark recursive belief attribution.**

| Effect of two or more agents | Evidence | Inference the user must make | Level |
|---|---|---|---|
| Overheard agent dialogue attracts, informs, and persuades more than direct address | Passive-social medium [15, 16]; vicarious persuasion [28, 41] | “They are talking to each other, not trying to influence me” | M2 |
| Groups of agents induce conformity; children conform where adults resist | Robot groups [32, 40]; LLM agent groups [37] | “How will they regard me if I dissent?” | M2 |
| Praise from two agents beats the same praise from one | Motor skill consolidation [36] | “Each of them judged me independently” | C, M2 |
| Contradicting agents induce productive confusion, depending on their relationship | Tutor and peer agents [10, 23] | “Which of them is right about the other’s claim?” | R |
| Observing a coach and a struggling peer supports learning | Vicarious learning [6]; robot pairs [34] | “The coach thinks the peer understands; it does not” | R |
| Opposing agents improve human judgment | Devil’s advocate [7]; debate [20] | “Their disagreement is genuine and independent” | C, R |
| Teaching a protégé that a mentor evaluates increases effort | Teachable agents [3, 5, 39] | “The mentor’s verdict on my protégé is a verdict on what I taught” | R, M2 |

Three observations follow. First, the inferences are about relations, not properties. Overheard dialogue persuades because listeners infer that the speakers are not targeting them [41], an M2 inference that is false in staged agent dialogue. Two agents’ praise outweighs one agent’s identical praise [36] only if the user takes the agents to have judged independently, which is a belief about how the agents are wired (C) rather than about what either believes of the other. Second, the relationship between agents is itself an independent variable: when two pedagogical agents contradicted each other to induce productive confusion [10], the effect depended on whether the pair was tutor–student or student–student [23]. Third, the effects track the development of recursive reasoning: seven- to nine-year-olds conformed to a robot group where adults resisted [40], consistent with a model of the group’s regard that children hold and adults discount. A first-order account can list these effects; the recursive account says what they have in common and when they should fail, namely when the user stops believing that the agents’ stances toward each other and toward the user are genuine, or that the agents are independent sources.

HAI has also developed design vocabularies for such configurations. One, the Dual Agent Model (DAM) that we propose, is a design framework for interaction with two social agents that treats the *relationship* between two agents as the unit of design and classifies configurations by each agent’s perceived internal state (experience, intelligence, authority [14]), by social role (Coach, Peer, Rival, Advocate [12]), and by participation structure (parallel address, inter-agent dialogue, mediated trialogue [13]); two agents are the minimal case that introduces a triangular social structure [17]. In our terms, participation structure is a lever on recursion: parallel address makes M2 salient, inter-agent dialogue foregrounds R while making M2 appear absent, and trialogue requires the user to track all of these at once. We now analyze three DAM configurations in which the user is observer, judge, and teacher.

*Example 1: Productive failure (Peer × Coach; user as observer).* A Peer agent struggles with a problem while a Coach agent guides it, and a child observes. Struggling before instruction benefits later learning [19], pairs of learners who collaboratively observe a tutorial dialogue can learn as much as the tutee [6], and robot pairs enacting such a relationship have been deployed with elementary school children [34]. What these accounts leave implicit is what the observer tracks. Suppose the Coach says “Good, now you’ve got it,” but the Peer’s next answer shows that it has not. The child now represents “the Coach thinks that the Peer understands, but the Peer is actually still confused.” A first-order model records two accurate beliefs (the Coach is knowledgeable; the Peer is confused) and misses what drives the scene: the urge to step in arises from the gap between the Coach’s model of the Peer and the Peer’s actual state. A Peer high in perceived experience but low in authority invites identification, while the Coach’s authority makes its misreading salient. This yields a design lever, since scripting the Coach’s misreading controls when the child moves from overhearer to participant, and a prediction: the scene is a second-order false-belief task enacted between agents, and such attribution develops between roughly five and ten years of age [29], so it should engage older children but pass younger ones by.

*Example 2: Structured dialectics (Advocate × Rival; user as judge).* Two agents argue opposing sides of a decision. An LLM-powered devil’s advocate arguing against an AI model’s recommendation can help groups use AI assistance more appropriately [7], and human judges identify correct answers more accurately after watching two language models debate than after consulting one [20]. The advantage rests on two assumptions that should be kept apart: that the debaters are independent sources (C), and that each genuinely takes the other to be wrong and will expose its errors (R). Balance theory [17] describes the resulting structure, a stable “two camps” triad that exists only because the user models the agents’ attitudes toward each other. When users do not adjudicate at this level, disagreement becomes a generic reason to discount AI: second opinions, even from another AI model, reduce over-reliance but increase under-reliance [24]. The same structure carries the main risk. A user may know that both agents are language-model instances (M0) and still believe that their disagreement is independent (C) and sincerely held (R). Because LLM agents can coordinate covertly through steganographic signals [25], apparent opponents could share a single target model of the user. This *illusion of deliberation* has two layers: a false C (the agents are taken to be independent) licenses a false R (staged opposition is read as each agent’s sincere model of the other). Literacy about the single-agent mechanism (M0) corrects neither. The relevant transparency is not which model underlies the agents, but how they were instantiated and instructed with respect to each other and to the user. That is a disclosure at C, and it is what makes the R attribution checkable.

*Example 3: Learning by teaching (Teachable Agent × Mentor; user as teacher).* In Betty’s Brain [3], students teach an agent, Betty, by building a causal concept map; Betty answers quiz questions by reasoning over that map, and a mentor agent, Mr. Davis, evaluates her answers. When Betty fails, the student can reason: “Mr. Davis thinks that Betty misunderstands this relation, but Betty is reasoning correctly from what I taught her; the error is in my map.” Here R contains M2: Betty’s knowledge is the student’s own model as taught, so the mentor’s model of Betty is an evaluation of the student delivered through a third party. Students make greater effort to learn for a teachable agent than for themselves, attributed to responsibility for the protégé and an ego-protective buffer against failure; in verbal protocols, children attributed mental states and responsibility to their agents [5]. The recursive model specifies the representation that makes such a buffer possible, and predicts an effect of participation structure: feedback addressed to the protégé lets the student hold the error at one remove, whereas the same feedback addressed to the student collapses that protective distance.

Across the examples, the consequential representation is never a property of a single agent. It is one agent’s model of another, held by a user who can see that it is wrong, or who wrongly assumes that it is genuine.

*From laboratory configurations to agentic products.* The same structure now appears outside HAI laboratories. Agentic systems delegate to subagents, pair a generating agent with a reviewing agent, or present several models’ answers side by side. A developer who reads “the reviewer agent approved this change” is relying on a configuration model (C): that the reviewer independently checked what the coding agent did, rather than accepting the coding agent’s own report that tests passed. Whether that model is accurate depends on how the agents were configured, which the interface rarely shows. The multi-agent effects in Table 1 predict what will follow: agreement among agents will be read as independent confirmation, and staged or accidental disagreement as genuine deliberation.

## 4 Implications for Elicitation

*A descriptor for commensurability.* Most elicitation methods (interviews, think-aloud, drawing, prediction tests) default to M0 questions such as “how does it work?” Reporting which levels a study targeted would improve commensurability across studies that use the label “mental model” for different objects, and recursion depth helps separate mental models of agents from anthropomorphism and folk theories.

*A coding rule.* To apply the scheme consistently, code each elicited statement in two steps. First, if it attributes no mental state, code it M0 (one agent) or C (several agents). Otherwise, write its attribution chain from the holder to the object (A→world, A→user, A→B→world, A→B→user). The first target gives the level: world is M1, the user is M2, another agent is R. Second, record depth as the number of arrows, so that level names what a statement is about and depth how far it nests. A statement is coded once, by its full chain: in Example 3, “the mentor thinks Betty misunderstands what I taught” is mentor→Betty→user, an R statement of depth 2 that contains M2, and is not coded separately as M2. A study then reports the distribution of chains and the maximum depth observed.

*Level-targeted probes.* We propose probes that explicitly target M1 (“what does it know about this situation?”), M2 (“what do you think it assumes about you?”), and R (“what does agent A think agent B believes, and is A right?”). A separate C probe asks about wiring, not minds (“do these agents see each other’s output or share instructions?”). For Example 1, the R probe is a second-order false-belief question adapted from developmental research [29] (“does the Coach know that the Peer is still confused?”); for Example 2, whether the participant believes the agents’ disagreement is independent (C) and sincerely held (R); for Example 3, whose error the mentor’s feedback is about.

*Role-reversal teach-back and nested-bubble drawing.* Teach-back asks participants to explain a system to someone else. A role-reversal variant asks them to speak *as the agent* describing the user, or as one agent describing another (“I am the mentor; Betty believes…”). Drawing studies of conversational agents [22] can likewise be extended with nested thought bubbles, in which participants draw what each party “thinks” about the others inside one another’s bubbles. Both make M2 and R inspectable without asking participants to reflect abstractly on recursion, and the depth of nesting becomes codable data.

*Behavioral paradigms.* Because higher-order models are often unverbalized, behavioral tests remain essential, and HAI’s experimental paradigms are ready-made instruments for them. Comparing behavior when the user is addressee versus overhearer, varying whether agents appear to judge independently, or checking whether participants detect a scripted misjudgment between agents can reveal M2 and R even in participants who deny attributing any mind to the agents.

*Dynamics.* Recursive models are coupled: an agent updates its user model from the user’s behavior, which is itself shaped by the user’s M2. Elicitation is therefore an intervention (telling participants that an agent has memory changes their M2 immediately), and longitudinal designs should treat the agent’s user model and the user’s M2 as co-evolving [42].

*Recursive transparency.* Explanations and disclosures in AI systems overwhelmingly target M0. The effects in Table 1 suggest disclosing what an agent currently assumes about the user (M2) and how multiple agents are configured (C), for instance whether they share instructions or a common objective, since that determines which R attributions can be true. For the workshop’s elicitation exercise, we predict that a coding agent with persistent context and memory elicits rich M1 and M2 content (“it assumes I know this codebase”), whereas a text-to-image generator elicits predominantly M0 and M1 content.

## 5 Limitations and Conclusion

Recursion is bounded in practice: the capacity for nested perspective-taking is limited to a few levels and varies across individuals [38]. We do not claim that users hold deep recursive models, only that elicitation should be able to detect the levels they do hold. Our account is a reinterpretation of published findings and an analysis of designed configurations rather than a new empirical result; the recursive inferences in Table 1 are hypotheses about mechanisms that the original studies did not measure, and the proposed methods require empirical and cross-cultural validation. Two cautions apply. The scheme describes users’ predictive representations; it should not be read as licence to design agents that invite mind attribution, nor as a claim that all users treat agents as human-like thinkers. And the relations among levels proposed in Section 2 (constraint, containment, possible conflict) are themselves hypotheses to test.

Mental model research in HCI inherited a picture of users understanding devices. Agents are not devices in this sense: users model them as minds that, in turn, model their users and each other. We have argued that mental models of agents are therefore recursive, proposed a level scheme that makes this structure explicit, shown that it accounts for multi-agent effects that HAI has documented for two decades (persuasion, conformity, motivation, learning, and deception), and outlined methods that elicit it. As multi-agent AI becomes ordinary, we hope recursion depth can serve the workshop community as a shared descriptor for comparing studies, and that the HAI literature can serve as a ready source of phenomena, paradigms, and predictions.

## ACKNOWLEDGMENTS

This work was supported by JST PRESTO Grant Number JPMJPR2522, Japan.